\ifdefined\pdfoutput
  \pdfoutput=1
\fi
\PassOptionsToPackage{unicode}{hyperref}
\PassOptionsToPackage{hyphens}{url}
\PassOptionsToPackage{dvipsnames,svgnames,x11names}{xcolor}
\documentclass[
  11pt,
]{article}
\usepackage{amsmath,amssymb}
\usepackage{iftex}
\ifPDFTeX
  \usepackage[OT1]{fontenc}
  \usepackage[utf8]{inputenc}
  \usepackage{textcomp} 
\else 
  \usepackage{unicode-math} 
  \defaultfontfeatures{Scale=MatchLowercase}
  \defaultfontfeatures[\rmfamily]{Ligatures=TeX,Scale=1}
\fi
\ifPDFTeX\else
\fi
\IfFileExists{upquote.sty}{\usepackage{upquote}}{}
\IfFileExists{microtype.sty}{
  \usepackage[expansion=false]{microtype}
  \UseMicrotypeSet[protrusion]{basicmath} 
}{}
\makeatletter
\@ifundefined{KOMAClassName}{
  \IfFileExists{parskip.sty}{%
    \usepackage{parskip}
  }{
    \setlength{\parindent}{0pt}
    \setlength{\parskip}{6pt plus 2pt minus 1pt}}
}{
  \KOMAoptions{parskip=half}}
\makeatother
\usepackage{xcolor}
\usepackage[margin=0.85in]{geometry}
\usepackage{graphicx}
\makeatletter
\def\maxwidth{\ifdim\Gin@nat@width>\linewidth\linewidth\else\Gin@nat@width\fi}
\def\maxheight{\ifdim\Gin@nat@height>\textheight\textheight\else\Gin@nat@height\fi}
\makeatother
\setkeys{Gin}{width=\maxwidth,height=\maxheight,keepaspectratio}
\makeatletter
\def\fps@figure{htbp}
\makeatother
\usepackage{float}
\ifLuaTeX
  \usepackage{selnolig}  
\fi
\usepackage{bookmark}
\IfFileExists{xurl.sty}{\usepackage{xurl}}{} 
\hypersetup{
  pdftitle={Navigating Molecular Fitness Landscapes: Epistatic Barriers, Mutation Operators, and Assay-Limited Search},
  pdfauthor={Alexander V. Spirov1,2 and Ekaterina M. Myasnikova2},
  colorlinks=true,
  linkcolor={blue},
  filecolor={Maroon},
  citecolor={Blue},
  urlcolor={blue},
  pdfcreator={LaTeX via pandoc}}

\title{Navigating Molecular Fitness Landscapes: Epistatic Barriers,
Mutation Operators, and Assay-Limited Search}
\author{Alexander V. Spirov\textsuperscript{1,2} and Ekaterina M.
Myasnikova\textsuperscript{2}}
\date{}

\begin{document}
\maketitle

\textsuperscript{1} Institute of Scientific Information for Social
Sciences of the Russian Academy of Sciences, Moscow, Russia.

\textsuperscript{2} Sechenov Institute of Evolutionary Physiology and
Biochemistry of the Russian Academy of Sciences, St.~Petersburg, Russia.

Correspondence:
\href{mailto:spirov@iephb.ru}{\nolinkurl{spirov@iephb.ru}}

ORCID: A. V. Spirov
\href{https://orcid.org/0000-0002-0509-6203}{0000-0002-0509-6203}; E. M.
Myasnikova
\href{https://orcid.org/0000-0001-6301-1012}{0000-0001-6301-1012}.

\subsection*{Abstract}\label{abstract}
\addcontentsline{toc}{subsection}{Abstract}

Directed molecular evolution searches high-dimensional sequence spaces
under limited experimental budgets. We examine how mutation operators,
initialization, epistatic representations and assay allocation influence
that search, using controlled synthetic landscapes and published
experimental sequence--binding measurements. In a constructed binary
benchmark with two- or three-site compensatory barriers, stringent
single-substitution hill climbing cannot leave a clonal starting
genotype, whereas matched-order random-mutation hill climbing (RMHC)
attains the known global optimum in 117/120 and 62/120 runs,
respectively, within 400 fitness evaluations. An elitist population
strategy with the same mutation order also attains the optimum, but less
often under this configuration. Diverse initial libraries alter the
ranking: on the three-site benchmark, non-elitist population selection
succeeds more frequently than RMHC. On four-symbol landscapes, pairwise
surrogate features do not consistently improve online search; their
value increases when informative examples are available, including in a
small assay-inclusive pilot. Reanalysis of experimental DNA aptamer
microarray data demonstrates transfer to a sequence-disjoint test set
and retrospective benefits from model-assisted candidate ranking. These
findings distinguish mutational accessibility, representation, and
decision utility. They support operator- and budget-aware experimental
design, not universal superiority of an algorithm or a demonstration of
prospective wet-lab improvement.

\textbf{Keywords:} directed evolution; fitness landscape; epistasis;
mutation operators; evolutionary computation; assay budget; aptamer
microarrays.

\section{Introduction}\label{introduction}

Directed evolution repeatedly generates variants, measures function and
selects candidates for further rounds. In molecular systems the number
of possible sequences is enormous, while synthesis, measurement and
screening impose finite budgets. Although populations can often be
screened in parallel, distinguishable measurements of individual
variants are particularly costly. The relevant optimization question is
therefore not simply how rapidly an algorithm climbs a landscape in
silico, but how it spends experimentally informative evaluations.

The structure of the genotype--fitness mapping affects the answer.
Independent contributions permit a relatively direct accumulation of
favorable substitutions. Sign epistasis, where the effect of one
substitution changes with the genetic background, can preclude some
uphill trajectories {[}1,2{]}. Compensatory substitutions need not be
individually favorable. Such dependencies are familiar in molecular
evolution, yet their practical consequences depend on the mutation
distribution, acceptance rule and the diversity of the starting library.
A fitness landscape alone does not determine search difficulty: an
operator defines which transitions it can propose.

Learning a sequence--function mapping provides a second route to more
efficient search. Gaussian process-guided protein engineering has
demonstrated the value of uncertainty-aware predictions {[}3{]}.
Contemporary machine learning methods exploit sequence, structure and
functional labels {[}4{]}, but extrapolation across regions of sequence
space remains difficult {[}5{]}. Recent active-learning-assisted
directed evolution achieved substantial experimentally validated gains
on an epistatic enzyme-engineering task {[}6{]}, and comparative studies
across protein landscapes emphasize the role of navigability in strategy
choice {[}7{]}. Fitness-landscape models have also been combined with
reinforcement learning {[}8{]}. These developments make it important to
compare a sophisticated predictor not merely with one baseline, but with
appropriately chosen mutation and selection policies.

We address three linked questions. First, under well-defined
compensatory barriers, what difference is attributable to mutation
order, and what difference remains between single-incumbent and
population search when their operators are matched? Second, under an
explicit assay budget, does greater representational capacity
necessarily yield better decisions? Third, do predictive improvements on
experimental sequence--binding data translate into useful retrospective
selection decisions? We move from elementary constructed landscapes to
broader synthetic benchmarks and then use the publicly available DNA
aptamer data of Knight et al.~{[}9{]} as an experimental grounding. Our
contribution is a controlled comparison of these factors, not the
invention of valley crossing or surrogate-assisted optimization.

\section{Materials and methods}\label{materials-and-methods}

\subsection{Discrete epistatic
barriers}\label{discrete-epistatic-barriers}

Binary genotypes of length \(L=12\) were partitioned into disjoint
blocks of size \(k=2\) (six pairs) or \(k=3\) (four triplets). The
fitness of a genotype was the mean of its block scores. A completely
zero block contributed 0.4, a completely one block contributed 1.0, and
any partially changed block contributed zero. The global optimum was
therefore the all-one genotype with fitness 1.0. The all-zero genotype
had fitness 0.4. For \(m=L/k\) blocks, total fitness is the sum of their
scores divided by \(m\). The benchmark was deliberately constructed to
isolate accessibility; its block scores are not biochemical
measurements.

The basic experiment (J) used contiguous blocks. The population-size
control (N) and diverse-library experiment (O) used interleaved blocks
of nonadjacent positions. Because mutation positions were sampled
uniformly, coordinate interleaving is a relabeling of the abstract
problem, not an independent demonstration of molecular long-range
interactions.

Random-mutation hill climbing (RMHC) maintained one incumbent and
accepted a proposal only if its measured fitness improved. Elitist
population selection, denoted \((\mu+\lambda)\), produced offspring from
uniformly sampled parents and retained the best \(\mu\) individuals
among parents and offspring. Non-elitist selection, \((\mu,\lambda)\),
retained offspring only. In J the population size was 8 and offspring
count 16; N compared parent sizes 4, 8 and 16, each with twice as many
offspring. No crossover or explicit diversity maintenance was included.
The single operator flipped exactly one uniformly selected position; the
matched-order operator flipped exactly \(k\) positions chosen uniformly
without knowledge of block membership; the mixed operator sampled its
order uniformly from one, two and three. An adaptive RMHC variant
increased mutation order after 20 and 40 consecutive unsuccessful
proposals and reset the counter on improvement.

Each condition included 120 seeded runs and 400 fitness evaluations. In
J and N the common starting genotype was measured once; populations
began with copies of it. In O, all algorithms within a replicate
received a common library of 8 or 16 distinct near-reference genotypes
with one to four positions flipped. These initial genotypes were charged
to the budget. RMHC retained the best initial variant; population
algorithms retained the library. The endpoint was whether the optimum
had ever been measured, not whether it remained in the last population.

\subsection{Four-symbol landscapes and model-guided
search}\label{four-symbol-landscapes-and-model-guided-search}

We also studied 24-position, four-symbol synthetic sequences. The
additive landscape used independent weighted target matches. The NK
landscape used cyclic local neighborhoods with \(K=3\) and seeded random
tables {[}10{]}. The compensatory landscape comprised 12 disjoint pairs:
two target matches contributed 1, one match contributed -0.65 and
neither match contributed 0. Landscape scores were deterministic and
noise-free; scores across landscape classes do not share a common
interpretation.

In E, compensatory pairs are adjacent; in G, H and I, they are randomly
matched. The ablation (E) compared RMHC with single or double
substitutions, mixed mutations, positional Ridge model-guided selection,
adaptive model-guided search and global random sampling. Nominal search
budgets were 200 proposals, with the initial observation supplied free.
The Ridge surrogate used categorical positional one-hot features with
regularization \(\alpha=3\). A model-guided policy ranked pools of 12
virtual candidates, measured the selected variant and retained
improvements. Mixed mutation order used equal probabilities of one or
two substitutions; adaptive variants chose two with probability 0.7
after 15 stagnant proposals, and the adaptive model also randomly
selected a candidate with probability 0.15. Models were fitted from 12
observations and updated every ten proposals. Model-free and
model-guided variants were compared over 24 landscape seeds per class.

In the representation control (G), compensatory pairs were randomized,
and all three surrogate variants used double substitutions: positional
features, positional plus true pair features (oracle topology), or
positional plus adjacent pair features. The online budget was 120
proposals plus the initial observation, 24 seeds per class. Models
ranked pools of 16 virtual double mutants, starting with 16 measured
examples and refitting every ten proposals. The term oracle refers only
to supplied interaction positions, not to foreknowledge of candidate
outcomes.

A separate ranking experiment (H) isolated selection quality from
changing trajectories. Each of 24 landscapes per class used a common
parent improved by 60 single-site proposals; nested training sets of 24,
72, 160 or 320 sequences alternated global samples and local double
mutants. Thirty candidate pools of 16 double mutants from this parent
were generated and ranked by each model. Regret was the highest measured
fitness in the pool minus that of the selected sequence. These are
retrospective, separately generated pools; unique-sequence disjointness
between training and candidate pools was not enforced. Repeated pools
were averaged at landscape level.

In the assay-inclusive experiment (I), the total budget of 120 counted
the initial observation, warm-up measurements and subsequently selected
variants. Each of 12 landscape seeds per class had warm-up allocations
of 24, 48 or 80 assays, mixing global and local double mutants. For each
allocation, the three policies shared initial observations and warm-up
data. Subsequent virtual pools of 16 double mutants could diverge as
parental trajectories changed; the random policy selected a candidate
without a model. The oracle pairwise and positional models ranked
candidates with the same Ridge regularization and refitted at
20-proposal intervals. Distinct warm-up allocations use distinct random
streams and are not nested.

\subsection{Experimental aptamer
measurements}\label{experimental-aptamer-measurements}

Knight et al.~{[}9{]} characterized binding of 30-nucleotide DNA
aptamers to allophycocyanin (APC) using DNA microarrays in a closed-loop
sequence design experiment. Our outcome is the published transformed
binding score, not a dissociation constant, catalytic rate or RNA
activity. The original supplementary workbook ST3
(gkn899\_KnightST3R1.xls) comprises 50,000 probe records with 44,131
distinct sequences and one missing numeric score. We removed the missing
value and averaged available scores by exact sequence (44,130 scored
unique sequences). ST5 (gkn899\_KnightST5R1.xls) contains 500 CT control
and 5,500 T1 test records. Replicates were averaged within each test
group; T1 contains 5,499 distinct sequences with no exact overlap with
ST3.

The predictors were Ridge regression with 120 fixed positional
nucleotide indicators (\(\alpha=100\)), and positional plus 464 adjacent
dinucleotide indicators (\(\alpha=200\)). Models were fitted to ST3
scores, not ST5; regularization differs between models, so the
comparison is not a pure feature ablation. Prediction metrics on T1 were
coefficient of determination and mean absolute error.

A separate retrospective analysis used recorded offspring from
generations G8--G9 whose parents were recorded in G1--G7. There were
5,500 qualifying edges (all qualifying children were G8), including 750
unchanged sequences. Models were fitted to the first chronological
observations of 31,868 G1--G7 sequences after excluding any sequence
that appeared as either endpoint in the late-generation test edges. This
exclusion uses retrospectively known sequence identities and is not a
deployable forward-time validation. Neither endpoint sequence appeared
in training, but whole lineages were not held out. Predicted changes
were differences between predicted child and parent scores. Observed
changes used the recorded child and parent measurements. After
eliminating unchanged sequences, 4,750 mutation edges in 2,249
parent-generation groups remained.

For groups with at least four observed mutated offspring (348 groups),
150 random four-offspring pools were sampled per group. Each pool's
recorded outcomes were hidden from the ranking policy. We compared
measuring one model-ranked candidate with measuring two candidates at
random, retaining the parent if no tested offspring showed positive
measured gain. All candidates were previously measured by the original
study; no unobserved sequences were assigned outcomes. The assay-count
comparison excludes historical model-training, parent measurement,
computational ranking and synthesis costs.

\subsection{Statistical analysis and
reproducibility}\label{statistical-analysis-and-reproducibility}

We report individual success proportions with 95\% Wilson binomial
intervals. J and N use independent method-specific seeds; replicate
numbers alone are not grounds for paired inference. O shares starting
libraries within each setting, permitting paired resampling at the
replicate level. Bootstrap intervals in the four-symbol studies use
paired landscape seeds. Retrospective Knight intervals resample
parent-generation groups, not randomly sampled pools. All intervals are
exploratory and unadjusted for multiple comparisons. An evaluation
denotes a charged fitness-function call, including repeated proposals;
it does not necessarily represent a distinct sequence. Only conditional
comparisons within each experiment are made; different budgets, outcomes
and landscape classes are not pooled.

\section{Results}\label{results}

\subsection{Mutation order determines accessibility on constructed
landscapes}\label{mutation-order-determines-accessibility-on-constructed-landscapes}

As illustrated in Figure 1, in the all-zero genotype a single-site flip
reduces a block's score from 0.4 to zero. A strictly improving one-site
walk cannot accept this first step; thus its zero success rate is a
direct consequence of construction. A whole-block flip, however,
increases that block's contribution to 1.0. In a physical sequence the
corresponding barrier might arise from compensatory interactions; our
numerical benchmark represents the abstract constraint, not its
biological frequency.

\begin{figure}
\centering
\includegraphics[width=1\textwidth,height=\textheight]{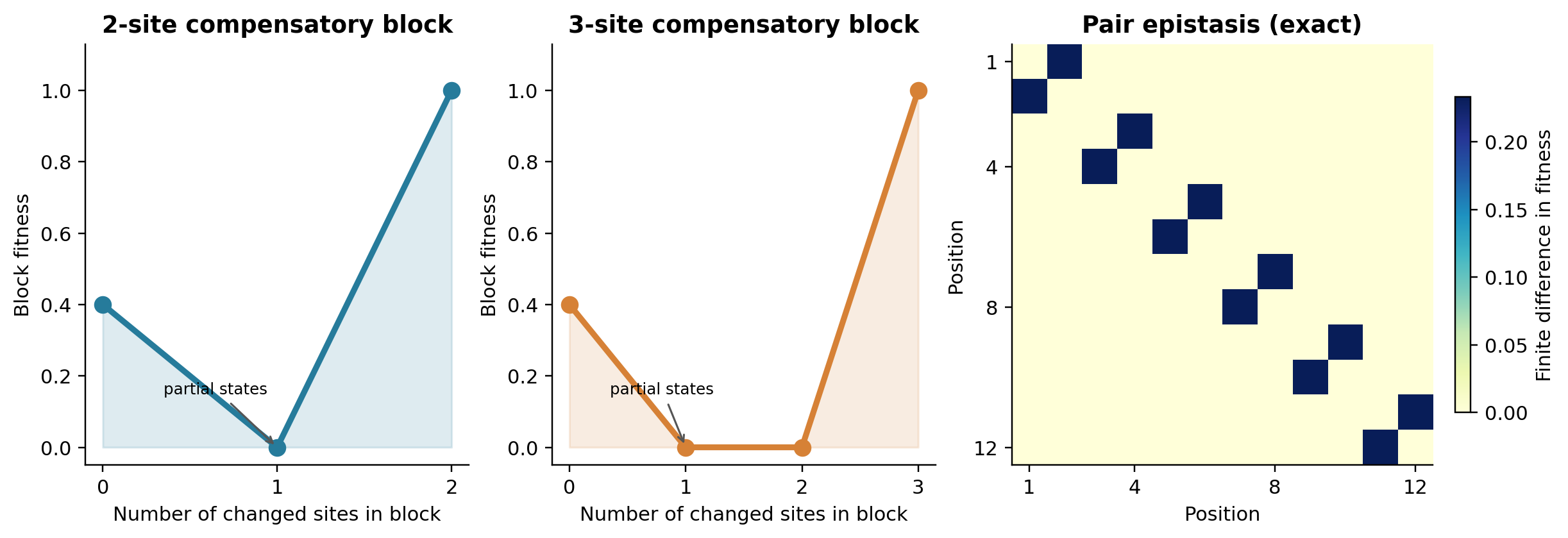}
\caption{\textbf{Constructed two- and three-site barriers.} Block scores
as a function of changed sites, and exact pairwise epistatic finite
differences on the all-zero background of the contiguous pair benchmark.
Entries are determined by the synthetic function rather than inferred
from data.}
\end{figure}

In the clonal benchmark J, strict single-substitution RMHC and plus
selection both failed in all runs. With mutation order matched to
barrier size, RMHC succeeded in 117/120 (97.5\%) pair-barrier runs
versus 56/120 (46.7\%) for elitist population search; the corresponding
triple-barrier results were 62/120 (51.7\%) versus 7/120 (5.8\%). This
is a large conditional algorithm difference even though the mutation
count is identical. Mixed mutation order reduced the advantage: on pair
barriers RMHC and plus selection succeeded in 99 and 105 runs
respectively; on triple barriers, in 5 and 22 runs. Adaptive RMHC
succeeded in 52 and 21 runs. The outcomes are shown in Figure 2.
Selecting for a mutation order compatible with the landscape is
therefore distinct from choosing the replacement algorithm.

\begin{figure}
\centering
\includegraphics[width=0.95\textwidth,height=\textheight]{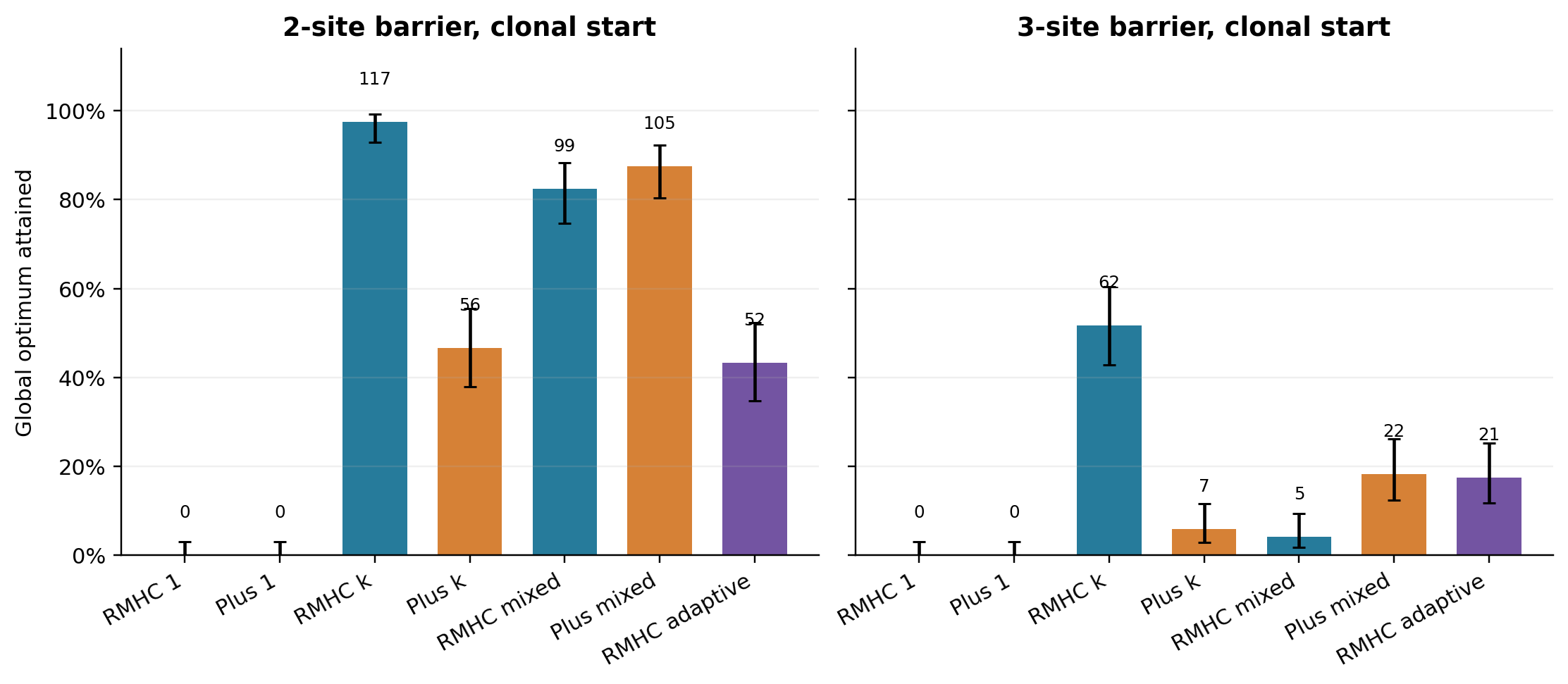}
\caption{\textbf{Effect of mutation order.} Counts above bars are
global-optimum hits among 120 runs; error bars show 95\% Wilson
intervals. Plus denotes elitist (8+16) selection. The matched operator
flips exactly the barrier-order number of randomly selected positions;
it does not know the interacting blocks.}
\end{figure}

\subsection{Initialization and population management can reverse the
ranking}\label{initialization-and-population-management-can-reverse-the-ranking}

The interleaved-block clonal control (N) compared RMHC with plus and
comma strategies at several population sizes under the same
400-evaluation budget and matched mutations. On pair barriers RMHC
attained the optimum in 118/120 runs, and on triple barriers in 64/120
runs. The best plus and comma configurations among those tested achieved
93/120 and 82/120 in pair barriers; for triple barriers, 6/120 and
25/120. The larger populations had fewer complete generations under the
fixed assay budget. These results do not control for the full range of
tuning, parent selection, recombination or diversity management.

The diverse-library control (O) changed the comparison (Figure 3). With
an initial library of eight sequences, the pair-barrier RMHC and plus
success counts were almost identical (71 and 72). On triple barriers,
comma selection achieved 17 successes versus 3 for RMHC with eight
initial variants, and 20 versus 8 with sixteen initial variants. The
paired differences (comma minus RMHC) were +0.117 and +0.100, with
exploratory 95\% bootstrap intervals {[}0.050, 0.183{]} and {[}0.017,
0.183{]}, respectively. These contrasts are conditional on shared
initial libraries. On binary landscapes, a fixed even number of flips
also preserves parity of the number of ones, so some diverse-start
genotypes cannot reach the all-one optimum under this operator; this
contributes a further structural limitation of the design.

\begin{figure}
\centering
\includegraphics[width=0.95\textwidth,height=\textheight]{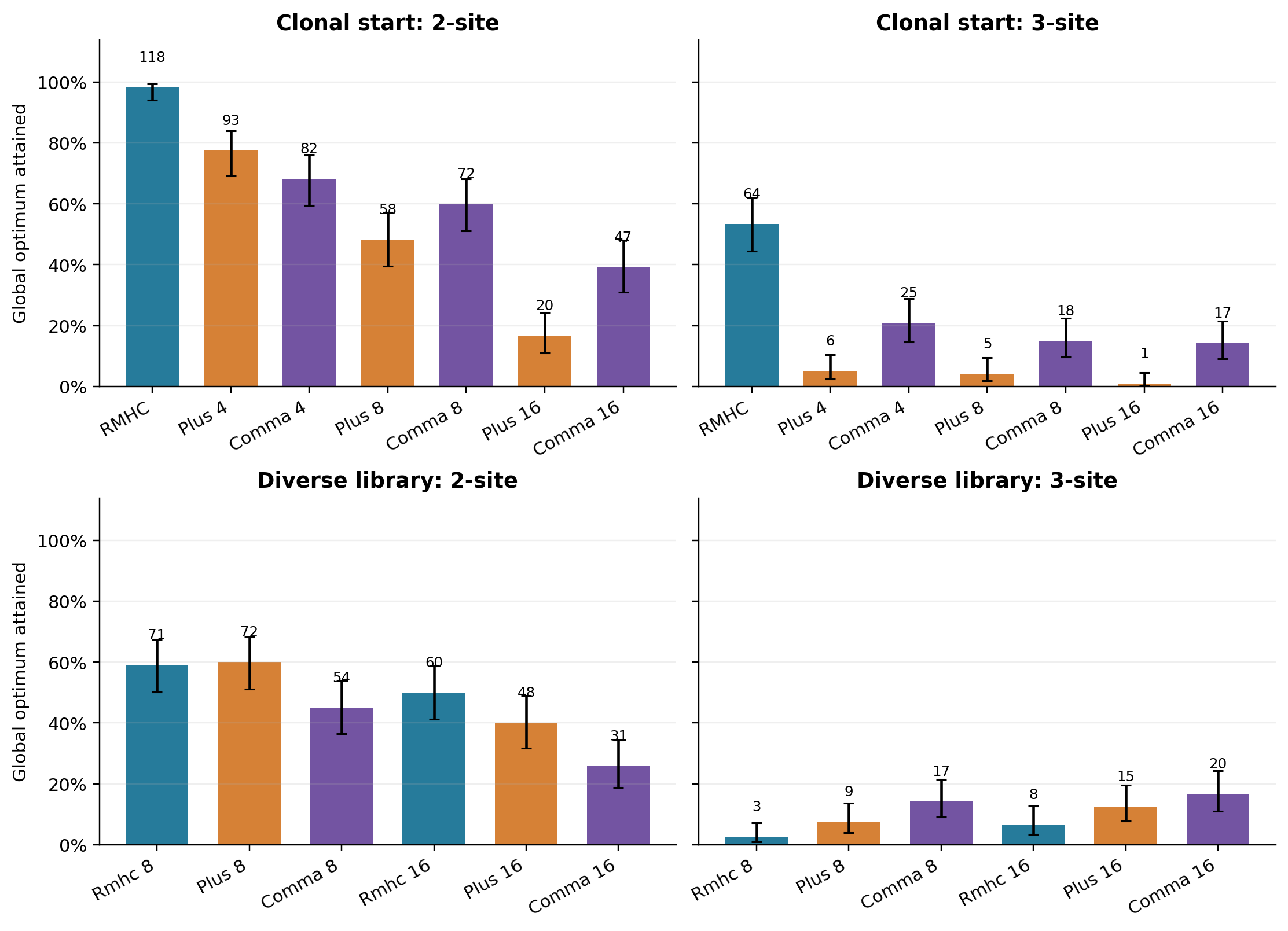}
\caption{\textbf{Population and initialization sensitivity.} Upper
panels: clonal starts, parent populations of 4, 8 or 16. Lower panels:
shared diverse libraries of 8 or 16 genotypes. Plus and comma denote
parent-plus-offspring and offspring-only replacement. All conditions:
400 charged evaluations, 120 runs, matched mutation order. Counts and
individual Wilson intervals are shown.}
\end{figure}

\subsection{Mutation operators can matter more than the
surrogate}\label{mutation-operators-can-matter-more-than-the-surrogate}

On four-symbol compensatory landscapes (E; Figure 4), double-only RMHC
yielded mean best fitness 0.2396, compared with 0.1111 for single-only
RMHC after 200 nominal assays. The paired difference was +0.1285
(exploratory 95\% interval +0.0764 to +0.1806). The adaptive
model-guided strategy attained 0.1840, below double-only RMHC.
Conversely, on additive landscapes single mutations performed better
than double mutations and model-guided policies reached the normalized
maximum. The NK experiments showed no robust advantage of adaptive
guidance over RMHC. Thus matching the proposal distribution to a
structured landscape may provide benefits even without a predictive
model.

\begin{figure}
\centering
\includegraphics[width=1\textwidth,height=\textheight]{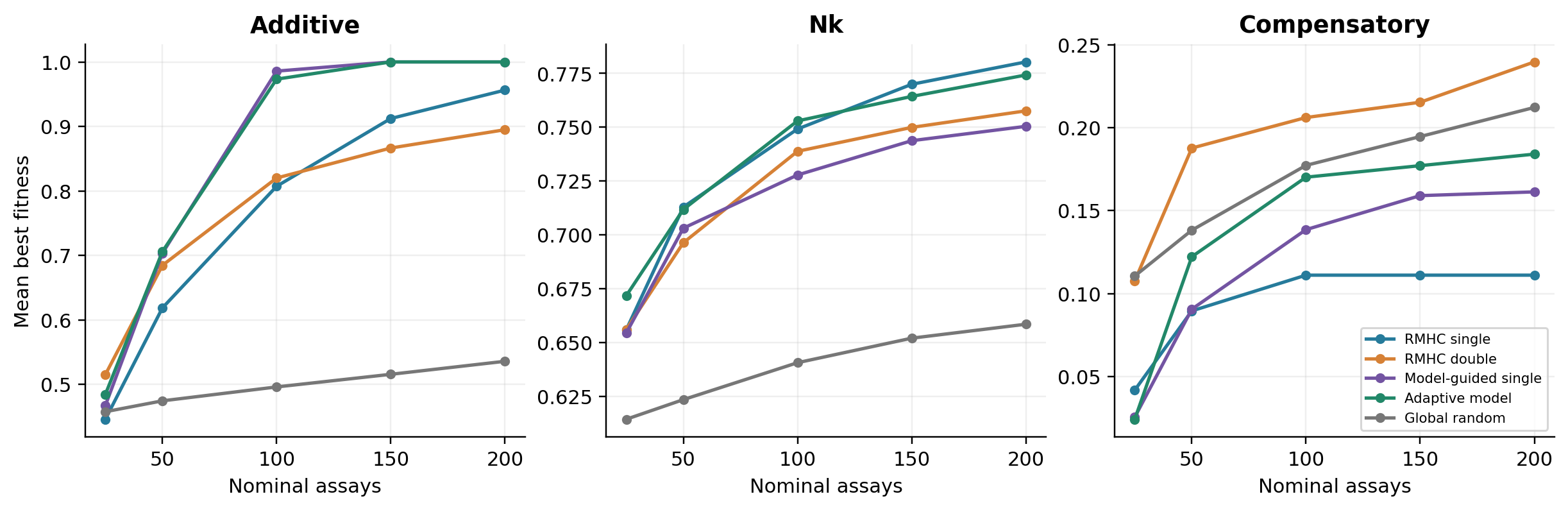}
\caption{\textbf{Mutation-operator and model-guidance ablation.} Mean
best assayed fitness versus nominal proposal count, 24 landscape seeds
per class. Each class has its own fitness scale. Selected methods are
shown; the complete set appears in Supplementary Figure S1. The initial
observation was not charged.}
\end{figure}

\subsection{The utility of epistatic features depends on data and assay
allocation}\label{the-utility-of-epistatic-features-depends-on-data-and-assay-allocation}

As summarized in Figure 5, supplying the actual compensatory pair
positions to a model did not reliably improve the online search (G): on
compensatory landscapes, the true-pair minus positional contrast was
-0.0313 (exploratory 95\% interval -0.0868 to +0.0208). Adjacent-pair
features also did not provide a clear gain over positional features.
Thus representational capacity alone is not sufficient.

With identical retrospective pools (H), the reduction in selection
regret from using oracle pairwise rather than positional features
increased from 0.0154 at 24 training observations to 0.0334 at 320, with
the latter interval {[}0.0262, 0.0418{]}. The improvements at
intermediate sizes were 0.0193 and 0.0294. This shows better ranking of
jointly generated examples in the benchmark; it is not a test of
extrapolation to strictly disjoint sequences or of discovery of unknown
interactions.

In the strict 120-assay pilot (I), models had to repay exploratory
training costs through later search. With 80 warm-up assays, mean best
compensatory fitness was 0.3681 for the oracle-pair model, 0.3149 for
the positional predictor and 0.3125 for random double mutation. The
paired oracle-minus-positional difference was +0.0531 (95\% exploratory
interval +0.0069 to +0.1042). At 24 or 48 warm-up assays, the relative
gains were less conclusive. The result at 80 is hypothesis-generating
because it comes from 12 seeds and several comparisons; it does not
establish an optimal universal warm-up allocation.

\begin{figure}
\centering
\includegraphics[width=1\textwidth,height=\textheight]{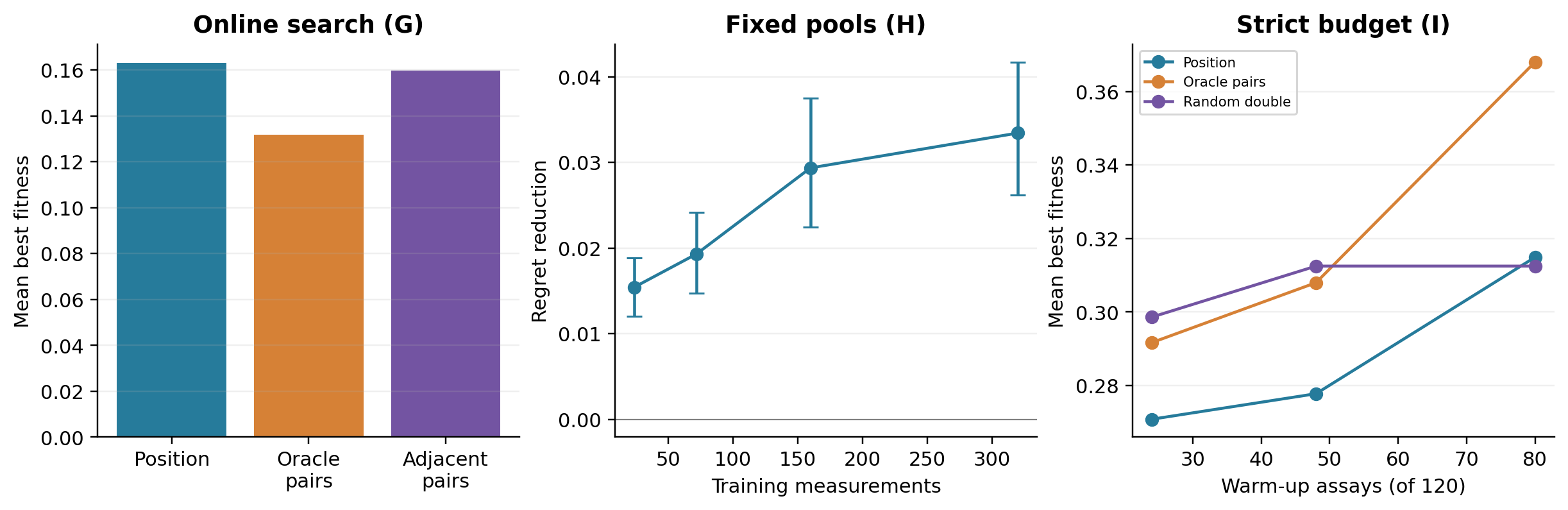}
\caption{\textbf{Representation, learnability and allocation.} Left:
online search at 120 nominal proposals (G). Middle: mean pairwise regret
advantage, with 95\% paired landscape-bootstrap intervals, on fixed
candidate pools (H). Right: final mean fitness under 120 charged assays
including warm-up (I). All panels use the compensatory class; the oracle
model receives true pair positions.}
\end{figure}

\subsection{Retrospective experimental
grounding}\label{retrospective-experimental-grounding}

The independent ST5 T1 sequence-level test (Figure 6) contains 5,499
distinct sequences not seen in ST3. The positional predictor yielded
\(R^2=0.4923\) and MAE 0.5652; the positional-plus-dinucleotide
predictor yielded \(R^2=0.5272\) and MAE 0.5398. These results confirm
transfer of a simple model to previously unseen sequences, not
independent evolutionary lineage. The experiments do not establish
superior prediction relative to the original Knight et al.~models.

Decision performance was assessed separately. For retrospectively
observed pools of four mutated offspring, one assay selected by the
positional predictor yielded a mean retained gain of 0.1196, compared
with 0.0857 for two random assays. The difference of 0.0339 had an
exploratory parent-group bootstrap interval {[}0.0246, 0.0439{]}. One
assay selected with the dinucleotide-augmented model yielded 0.1132.
Thus better independent prediction in ST5 does not imply better
retrospective decision quality in the different late-generation
analysis. Importantly, the apparent saving concerns the number of
selected offspring measurements within an existing candidate pool, not
the total experimental cost of training, generating or measuring a
molecular library.

\begin{figure}
\centering
\includegraphics[width=0.94\textwidth,height=\textheight]{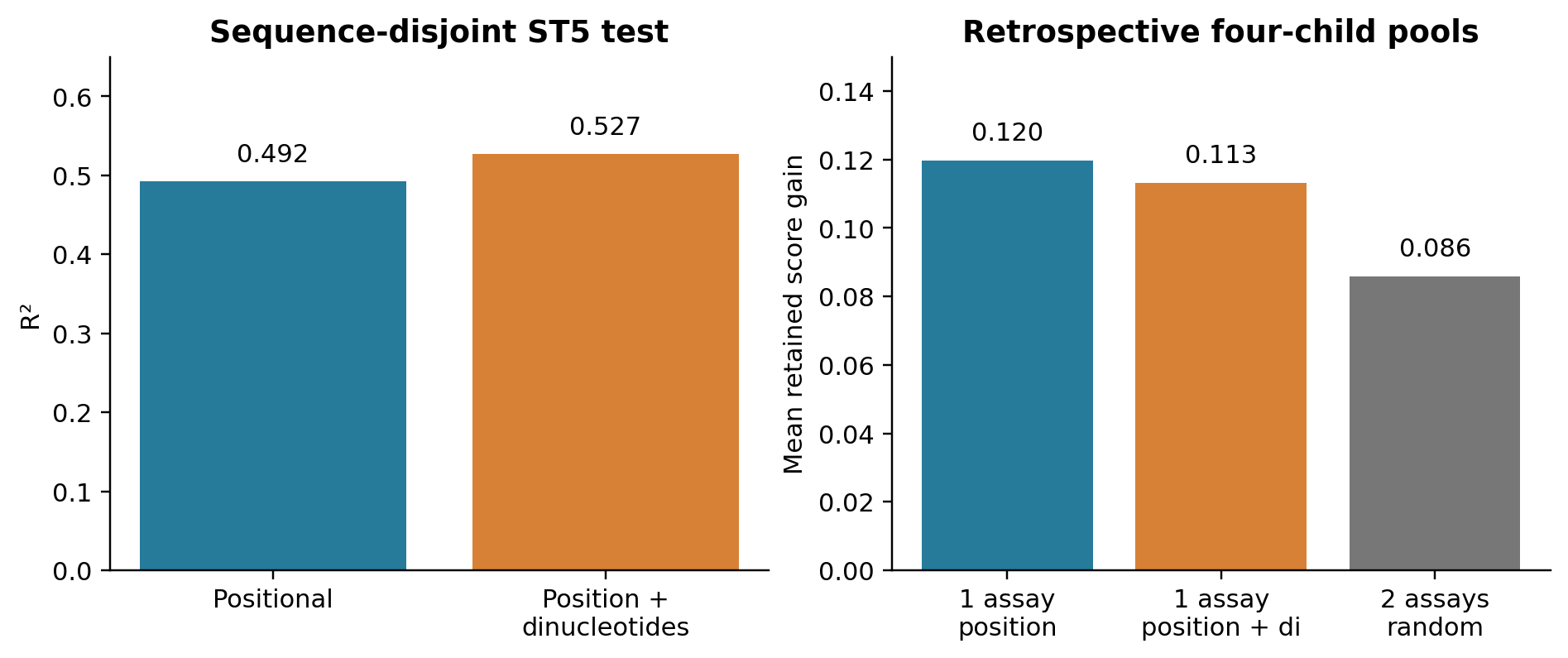}
\caption{\textbf{Experimental sequence-binding data.} Left: T1 test
performance on 5,499 distinct sequence-disjoint aptamers. Right: mean
retained observed binding-score gain for three retrospective decision
policies on 348 parent-generation groups with four-offspring pools. The
latter analysis uses separate late-generation predictors and eligibility
criteria; it does not demonstrate new wet-lab evolution.}
\end{figure}

\section{Discussion}\label{discussion}

\subsection{Accessibility and competition are different
mechanisms}\label{accessibility-and-competition-are-different-mechanisms}

Our deliberately simple block landscape separates what an operator can
reach from what an algorithm is likely to find within a limited budget.
The first property is partly analytic: single-site strict hill climbing
cannot exit the reference in these constructed examples. The large
difference between RMHC and population selection under identical
matched-order mutations is more informative. A single incumbent
repeatedly allocates the entire assay budget to improving its current
genotype, whereas an elitist population allocates offspring among
multiple parents and uses generational survivor selection. This can slow
the exploitation of easily assembled blocks in this setting.

The result is reversed or attenuated when initial diversity is
available. Non-elitist population selection can retain offspring without
requiring monotonic advantage at each replacement and can search from
multiple starting genotypes. The triplet results from diverse initial
libraries demonstrate this sensitivity. Consequently, neither the
zero-hit single-mutant control nor the strong clonal-start RMHC result
warrants general claims about the inferiority of classical in vitro
selection. Real directed evolution can sample multiple mutations,
recombinants, broad initial libraries and neutral or deleterious
intermediates at frequencies unlike those in our discrete model.

\subsection{Representation, learnability and optimization
utility}\label{representation-learnability-and-optimization-utility}

The synthetic experiments distinguish three requirements. A surrogate
must be capable of representing interactions, training observations must
be informative about them, and the proposal and selection policy must
exploit what is learned. The oracle-pair features fulfill the first
requirement by construction. The online experiment shows that this is
not enough when informative data are sparse or candidate proposals are
inefficient. Fixed-pool performance improves as training observations
accumulate, and a favorable regime appears when the training cost is
charged. More complex nonlinear or uncertainty-aware predictors may make
more efficient use of the same observations {[}3--8{]}, but they must be
compared against matched mutation and experimental budget baselines.

Our oracle representation provides the interaction topology rather than
discovering it. In practice, candidate interaction maps from molecular
structure or prior experiments can be incomplete, inaccurate or
condition dependent. The present experiments therefore suggest testing
robustness to unknown topology, not assuming that it will be available.
The H experiment also permits overlap between generated training and
candidate sequences; strictly sequence-disjoint ranking tests would
strengthen evidence of generalization.

\subsection{Relationship to molecular
engineering}\label{relationship-to-molecular-engineering}

The experimentally grounded component is retrospective. DNA aptamer
microarray measurements supply an accessible test case in which sequence
identity, binding scores and parental relationships are recorded
explicitly. Our results indicate why a lab may benefit from separating
prediction accuracy, candidate ranking and realized assay gains. In
assay-limited workflows it is possible in principle to earmark candidate
slots for single- and multi-site changes, compare policies against
starting-library matched controls, track the number of actually measured
designs, and summarize best measured function and the diversity of
retained variants. The same abstract accounting can inform addressable
measurements of other molecules, but different display technologies and
molecular functions require their own validated cost and measurement
models.

The conclusions are restricted to controlled numerical landscapes and a
non-pathogenic protein binding dataset. No claim is made about
improvement of biological activity in a new experimental system, a
quantitative benefit for pooled selection or microfluidics, or the
prevalence of two- and three-site barriers. The simulations omit
measurement noise, assay-to-assay dependence, recombination and
differential synthesis costs. The empirical scores may contain
experimental noise and are related by ancestry; positive observed change
is not necessarily a positive latent binding effect. The comparisons
were exploratory rather than preregistered. These limitations define
concrete directions for benchmarking and independent experimental
validation.

\section{Conclusions}\label{conclusions}

Effective molecular search depends on the compatibility of landscape
structure, mutation operators, starting diversity, selection and the
cost of acquiring informative measurements. Constructed compensatory
barriers provide transparent tests of operator accessibility and permit
controlled comparisons of competing search policies. Higher-order
proposals can yield decisive improvements under certain starting
conditions, but population diversity and non-elitist replacement can
change the ranking. Epistatic representations improve candidate
decisions in some data-rich regimes, rather than conferring an automatic
online advantage. Experimental DNA aptamer reanalysis supports the
importance of separating predictive transfer from decision performance.
These conditional design principles offer an experimentally testable
basis for connecting evolutionary computation with directed molecular
evolution.

\subsection*{Data and code
availability}\label{data-and-code-availability}
\addcontentsline{toc}{subsection}{Data and code availability}

The source package is accompanied by ancillary material: generated
per-run synthetic outcomes, scripts, aggregate experimental results, a
figure-regeneration program and supplementary information. The original
experimental workbooks are available from Knight et al.~{[}9{]},
Supplementary Tables 3 and 5, via
\href{https://doi.org/10.1093/nar/gkn899}{doi:10.1093/nar/gkn899}. They
are not redistributed here. The provided reanalysis script reads those
original workbooks. Supplementary Information describes validation
units, accounting and the scope of reruns. The scripts are archived as
separate experiments rather than a single monolithic workflow.

\subsection*{Declaration of AI
assistance}\label{declaration-of-ai-assistance}
\addcontentsline{toc}{subsection}{Declaration of AI assistance}

Generative AI (ChatGPT, OpenAI) assisted with computational experiment
design, code development and debugging, numerical analyses and
visualizations, literature lookup, and drafting and editing the
manuscript. AI is not an author. Responsibility for the scientific
interpretation and the final submitted version rests with the named
authors.

\subsection*{References}\label{references}
\addcontentsline{toc}{subsection}{References}

\begin{enumerate}
\def\labelenumi{\arabic{enumi}.}
\item
  Weinreich DM, Delaney NF, DePristo MA, Hartl DL. Darwinian evolution
  can follow only very few mutational paths to fitter proteins.
  \emph{Science}. 2006;312:111--114.
  \href{https://doi.org/10.1126/science.1123539}{doi:10.1126/science.1123539}.
\item
  Romero PA, Arnold FH. Exploring protein fitness landscapes by directed
  evolution. \emph{Nat Rev Mol Cell Biol}. 2009;10:866--876.
  \href{https://doi.org/10.1038/nrm2805}{doi:10.1038/nrm2805}.
\item
  Romero PA, Krause A, Arnold FH. Navigating the protein fitness
  landscape with Gaussian processes. \emph{Proc Natl Acad Sci USA}.
  2013;110:E193--E201.
  \href{https://doi.org/10.1073/pnas.1215251110}{doi:10.1073/pnas.1215251110}.
\item
  Notin P, Rollins N, Gal Y, Sander C, Marks D. Machine learning for
  functional protein design. \emph{Nat Biotechnol}. 2024;42:216--228.
  \href{https://doi.org/10.1038/s41587-024-02127-0}{doi:10.1038/s41587-024-02127-0}.
\item
  Freschlin CR, Fahlberg SA, Heinzelman P, Romero PA. Neural network
  extrapolation to distant regions of the protein fitness landscape.
  \emph{Nat Commun}. 2024;15:6405.
  \href{https://doi.org/10.1038/s41467-024-50712-3}{doi:10.1038/s41467-024-50712-3}.
\item
  Yang J, Lal RG, Bowden JC, Astudillo R, Hameedi MA, Kaur S, Hill M,
  Yue Y, Arnold FH. Active learning-assisted directed evolution.
  \emph{Nat Commun}. 2025;16:714.
  \href{https://doi.org/10.1038/s41467-025-55987-8}{doi:10.1038/s41467-025-55987-8}.
\item
  Li FZ, Yang J, Johnston KE, Gürsoy E, Yue Y, Arnold FH. Evaluation of
  machine learning-assisted directed evolution across diverse
  combinatorial landscapes. \emph{Cell Syst}. 2025;16:101387.
  \href{https://doi.org/10.1016/j.cels.2025.101387}{doi:10.1016/j.cels.2025.101387}.
\item
  Sun H, He L, Deng P, et al.~Accelerating protein engineering with
  fitness landscape modelling and reinforcement learning. \emph{Nat Mach
  Intell}. 2025;7:1446--1460.
  \href{https://doi.org/10.1038/s42256-025-01103-w}{doi:10.1038/s42256-025-01103-w}.
\item
  Knight CG, Platt M, Rowe W, Wedge DC, Khan F, Day PJR, McShea A,
  Knowles J, Kell DB. Array-based evolution of DNA aptamers allows
  modelling of an explicit sequence-fitness landscape. \emph{Nucleic
  Acids Res}. 2009;37:e6.
  \href{https://doi.org/10.1093/nar/gkn899}{doi:10.1093/nar/gkn899}.
\item
  Kauffman SA, Weinberger ED. The NK model of rugged fitness landscapes
  and its application to maturation of the immune response. \emph{J
  Theor Biol}. 1989;141:211--245.
  \href{https://doi.org/10.1016/S0022-5193(89)80019-0}{doi:10.1016/S0022-5193(89)80019-0}.
\end{enumerate}

\end{document}